\documentclass[10pt]{article}
\usepackage[a4paper,margin=1.6cm]{geometry}
\usepackage[T1]{fontenc}
\usepackage{lmodern}
\usepackage{amsmath,amssymb,bm}
\usepackage{graphicx}
\usepackage{booktabs}
\usepackage{array}
\usepackage{xcolor}
\usepackage{xspace}
\usepackage{placeins}
\usepackage[numbers,super,sort&compress]{natbib}
\usepackage{multibib}
\newcites{NPM}{Methods references}
\usepackage{authblk}
\usepackage{caption}
\DeclareCaptionLabelSeparator{bar}{\ $|$\ }
\usepackage{hyperref}
\usepackage{orcidlink}
\hypersetup{colorlinks=true,linkcolor=blue!50!black,citecolor=blue!50!black,urlcolor=blue!50!black}
\newcommand{\eprint}[2][]{Preprint at \url{https://arxiv.org/abs/#2}}

\newcommand{\bnb}{\ensuremath{\langle|B_n|\rangle/\langle|B|\rangle}}

\newcommand{\fqs}{\ensuremath{\langle f_{\mathrm{QS}}\rangle}}
\newcommand{\fqst}{\ensuremath{\langle\tilde f_{\mathrm{QS}}\rangle}}
\newcommand{\widefig}[1]{\makebox[\textwidth][c]{\includegraphics{#1}}}
\renewcommand{\figurename}{Fig.}
\makeatletter
\newenvironment{edfigure}{\par\smallskip\noindent\begin{minipage}{\textwidth}\centering\def\@captype{figure}\captionsetup{font=footnotesize,hypcap=false}}{\end{minipage}\par\smallskip}
\newenvironment{edtable}{\par\smallskip\noindent\begin{minipage}{\textwidth}\centering\def\@captype{table}\captionsetup{font=footnotesize,hypcap=false}}{\end{minipage}\par\smallskip}
\makeatother

\makeatletter
\renewcommand\section{\@startsection{section}{1}{\z@}{-3ex plus -1ex minus -.2ex}{1.2ex plus .2ex}%
  {\normalfont\large\bfseries}}
\renewcommand\subsection{\@startsection{subsection}{2}{\z@}{-2.2ex plus -.6ex minus -.2ex}{0.6ex plus .1ex}%
  {\normalfont\normalsize\bfseries}}
\makeatother

\title{The ability to build vacuum stellarators is predetermined}
\author[1,*]{Pedro F.~Gil\,\orcidlink{0009-0000-1480-186X}}
\author[1]{Alan A.~Kaptanoglu\,\orcidlink{0000-0002-6337-2907}}
\affil[1]{\small{Department of Aeronautics and Astronautics, University of Washington, Seattle, Washington 98195, USA}}
\affil[*]{pfgil@uw.edu}
\date{}

\begin{document}

\maketitle

\begin{abstract}
Stellarators confine a plasma in a three-dimensional magnetic field made by external coils, and the coils often decide
whether a design can be built. Which stellarators admit coils within reactor-relevant engineering limits, and how
accurately those coils must reproduce the target field, have remained open questions. Here we show, from 2.04 million coil sets
for 193{,}348 reactor-relevant vacuum stellarators, that the ``plasma'' largely settles both questions before any coil is
designed. The plasma \textit{boundary} predicts the field error that coils reach and the complexity of their shapes, which
confirms earlier analytic and data-driven work. The plasma \textit{quasisymmetry} determines the sensitivity of a coil set; we show that more quasisymmetric stellarators are much more sensitive to coil field errors and coil manufacturing errors. In this sense, coil feasibility is predetermined by the plasma design.
\end{abstract}

Stellarators promise steady-state magnetic fusion without reliance on large plasma currents, but this requires overcoming the engineering of non-planar three-dimensional coils~\cite{helander2014theory}. Their design usually proceeds in two stages. The first stage shapes the plasma boundary for good particle confinement, judged by a proxy such as the two-term
quasisymmetry (QS) error $\fqs$~\cite{boozer1983isomorphic,nuhrenberg1988qh,landreman2022precise} or the quasi-isodynamic (QI) residual $r_{\mathrm{QI}}$~\cite{goodman2023qi}.
The second stage
designs coils that reproduce the field on that boundary within engineering limits on their length, curvature and
distances~\cite{merkel1987,landreman2017regcoil,zhu2018focus}.
The coils often decide whether a design can be built. The non-planar coils of Wendelstein 7-X (W7-X) had to meet
stringent tolerances~\cite{bosch2013w7x,pedersen2016w7x,lazerson2018errorfields}, and the construction of the
National Compact Stellarator Experiment (NCSX) was stopped after its cost and schedule grew, driven by the complex geometry
and tight tolerances of its components~\cite{neilson2010ncsx}. How well the coils reproduce the target is measured by the field error, the mean
magnitude of the coil field normal to the plasma boundary over the mean field strength,
\begin{equation}\label{eq:e}
e=\bnb.
\end{equation}
Large databases of optimized plasmas now enable broad exploration of the stellarator design space and statistical studies of coil properties. The QUASR
database~\cite{giuliani2024direct,giuliani2024comprehensive,quasr_zenodo} holds hundreds of thousands of quasisymmetric
vacuum stellarators, and the ConStellaration dataset~\cite{cadena2025constellaration} holds tens of thousands of
quasi-isodynamic ones, and a recent dataset adds coils to a part of
them~\cite{ewers2026coilstellaration}. 
Here we investigate the correlations between stellarator plasma boundary and coil metrics with a database of 2.04 million coil designs for 193{,}348 plasmas of QUASR and
ConStellaration, at the scale of a reactor and under engineering limits typical of recent power-plant designs~\cite{hegna2025infinity,lion2025stellaris}. Our coil solver, which is about three orders of magnitude faster than existing
codes~\cite{zhu2018focus,landreman2021simsopt} and described in a companion paper~\cite{gil2026fastcoil}, made computing this database affordable.  

Throughout this paper, a ``plasma'' means a vacuum stellarator field specified by its
boundary, without plasma pressure or current.

We address five open questions regarding stellarator design:
\begin{enumerate}
\item\label{q:coils} Can the difficulty of the coils be
foreseen from the plasma boundary alone? 
\textit{Largely yes. From the boundary alone, a neural network predicts the field error nearly as well as any method could.}
\item\label{q:sets} Which properties of the plasma and of the limits set the field error and the shape of the coils?
\textit{Four quantities known before optimization explain half to two-thirds of the variance of the logarithm
of the field error through Eq.~\eqref{eq:elaw}, and a neural network on the boundary raises this to 82--92\%. The
gradient scale length $L_{\nabla B}$~\cite{kappel2024gradient} best predicts the shapes of coils for quasisymmetric plasmas.}
\item\label{q:tol} How large a coil field error do quasisymmetry and quasi-isodynamicity tolerate, and
how does the tolerance differ between plasmas?
\textit{The QS or QI error added by the coils grows linearly with the field error, so more precise QS or QI stellarators require much lower field errors. }
\item\label{q:res} Do the final metrics depend strongly on particular field error harmonics, and should coil optimization target
them?
\textit{The harmonics near resonance set the displacement of the final boundary and are essentially
independent of quasisymmetry. A small benchmark showed that weighting the high-toroidal-mode harmonics in optimization lowers them only by moving the error to the
low harmonics, so the QS error and the alpha losses are unchanged.
}
\item\label{q:sens} What determines how large a coil-build error, a deviation of the built coils from their designed
shapes, a stellarator tolerates?
\textit{Tolerance to coil-build errors is usually sought in the optimization of the coils, through sensitivity
analysis~\cite{zhu2018hessian,zhu2019hessian} and stochastic
optimization~\cite{lobsien2018tolerances,lobsien2020improved,wechsung2022stochastic,glas2022global,gil2026stochastic,gallegos2026depth}.
We find that the plasma itself mostly sets this tolerance.}
\end{enumerate}

\subsection*{Coil problem and database}\label{sec:database}
Each design minimizes the normal field of filamentary coils on the target boundary under hard limits on the length and curvature of the coils and on their distances to each other and to the plasma. Every plasma is scaled to the ARIES-CS power-plant
study~\cite{najmabadi2008aries}, with a minor radius of 1.70\,m and a field of 5.7\,T on the axis. 

The database holds 161{,}192 quasi-axisymmetric (QA) and quasi-helical (QH) plasmas of QUASR, and 32{,}156 quasi-isodynamic plasmas of ConStellaration, which remain after filters on shape and near-duplicates. Four scans of the QUASR plasmas and one of the ConStellaration plasmas differ in their coil limits, which Methods and Extended Data Table~\ref{tab:limits} describe.

The magnetic
field from these fixed-boundaries defines the plasma's quasisymmetry error $\fqs$ and  quasi-isodynamic residual $r_\text{QI}$.

Every design is evaluated again, after its optimization, for its field error, its limits and the linking of its coils. Nine quadratic-flux-minimizing (QFM) surfaces~\cite{dewar1994qfm} of the coil field approximate its final self-consistent flux surfaces. 
On each surface we compute the final rotational transform and the final quasisymmetry
error $\fqst$, where the tilde marks quantities computed self-consistently from the coils. 
A design is ``feasible'' when its coils are unlinked, meet the distance limits, and the final quasisymmetry does not degrade too much, $\fqst \leq 100\fqs$. 

\subsection*{What determines coil--plasma self-consistency}\label{sec:complexity}
Stellarators often require very complex coils to reach field errors small enough for the plasma and coils to be
reasonably self-consistent. Nonetheless, a simple scaling law in four quantities, which are known before any coil is designed, predicts much of the field error. Within each class of plasmas it follows a power law,
\begin{equation}\label{eq:elaw}
e=e_0\,N_c^{-a}\,n_{\mathrm{fp}}^{-b}\,A^{c}\,\kappa_{\mathrm{lim}}^{-d},
\end{equation}
where $N_c$ is the number of coils per half field period, $n_{\mathrm{fp}}$ the number of field periods, $A$ the aspect
ratio and $\kappa_{\mathrm{lim}}$ the largest coil curvature allowed. The law explains half to two-thirds of the variance of the logarithm of the field error, as Fig.~\ref{fig:phys}a,b, Table~\ref{tab:exponents} and Extended Data Fig.~\ref{fig:dbqse}d--f show.
At a fixed number of field
periods and aspect ratio the field error falls close to the inverse cube of the number of coils.
Measures of the boundary shape add little once these four quantities are known, as Fig.~\ref{fig:phys}b shows. Including the $L_{\nabla B}$ metric yields little benefit in part because it correlates strongly
with the aspect ratio of quasisymmetric plasmas~\cite{kappel2026complexity}. The
degree of quasisymmetry of the plasma also has little effect on the field error that its coils reach. It sets instead the field error that the
plasma \textit{tolerates}, as the tolerance law below shows.

To further illustrate that the plasma itself largely decides which coil designs succeed, we trained a neural network. It is given only the Fourier coefficients
of the boundary, the number of field periods, the number of coils and the coil limits of the scan, and predicts the logarithm of the field error of plasmas it has not seen with 82--92\% of its variance explained, as Fig.~\ref{fig:phys}b and Extended Data Fig.~\ref{fig:dbboundary} show. 
Nearly identical boundaries still end with different best field errors, a scatter of about 5\% of the variance,
so no prediction from the boundary can explain more than about 95\%.

\subsection*{What determines coil shapes}\label{sec:shapes}
\begin{figure}[!htb]\centering
\widefig{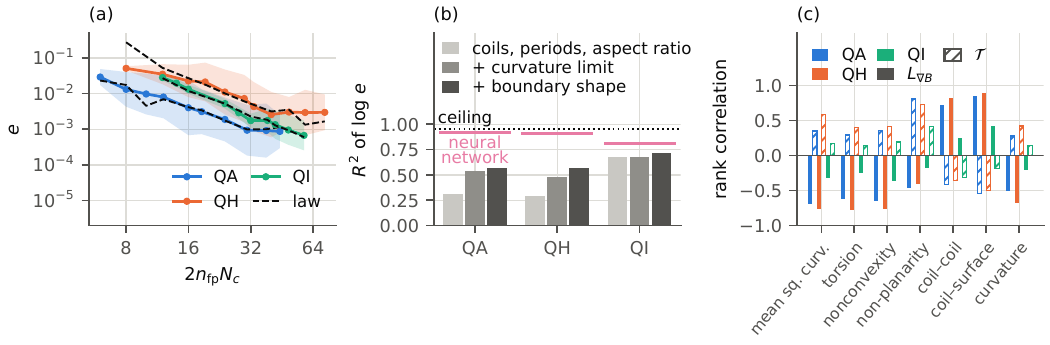}
\caption{\textbf{What sets the field error and the shape of the coils.} (a)~Field error against the total number of
coils, geometric mean and one standard deviation, with the fitted power law. (b)~Variance of the logarithm of the
field error explained by Eq.~\eqref{eq:elaw}, term by term, and with a measure of the shaping of the boundary added. Pink lines illustrate the share that the neural network explains, and the dotted line the ceiling set by near-duplicate plasmas.
(c) Correlation of the gradient scale length $L_{\nabla B}$ (solid) at fixed class, number of field periods, and coil count, and of
the mean geodesic torsion $\mathcal T$ of the field lines on the boundary (hatched) with the mean squared curvature,
torsion, nonconvexity, non-planarity and largest curvature of the coils and with the minimum coil--coil and coil--surface
distances.}\label{fig:phys}
\end{figure}

Scalar measures of the boundary shape contribute little to the prediction of the field error, yet they predict the shape of the coils well, as Fig.~\ref{fig:phys}c and Extended Data Fig.~\ref{fig:bcoil} show.
Many curvature measures of the boundary are redundant, and three suffice, the gradient
scale length $L_{\nabla B}$, the mean geodesic torsion $\mathcal T$ and the mean normal curvature $\mathcal K$ of the
field lines on the boundary~\cite{pavone2026geodesic}. Among quasisymmetric plasmas of the same class, number of field periods and coil count, $L_{\nabla B}$ alone explains much of the variance of the curvature, torsion, nonconvexity  and distances of the coils, and $\mathcal T$ that of their non-planarity. 
No single measure predicts the coils of quasi-isodynamic plasmas well. Their shapes still follow from the boundary, since the neural network predicts the length, curvature, torsion and distances of the coils of all three classes, as Extended Data Fig.~\ref{fig:dbboundary} shows. 
Coil shapes are mostly determined by the shape of the plasma boundary.

\subsection*{A tolerance law for the field error}\label{sec:tolerance}
We now address another important question in stellarator optimization, namely how much coil field error can a stellarator tolerate before its quasisymmetry degrades? Past work has usually chosen this threshold heuristically and checked each coil solution afterwards for degradation. Since quasisymmetry is a proxy for the confinement of alpha particles, a threshold set too loosely often leaves the final design with degraded confinement.
We model the final error as the sum in quadrature of the plasma's error and the final self-consistent error added by the coils,
\begin{equation}\label{eq:law}
\fqst^2=\fqs^2+\bigl(k_0\,e^{p}\bigr)^2,
\end{equation}
with one exponent $p$ for all three quasisymmetry classes and one coefficient $k_0$ for each, and with $r_{\mathrm{QI}}$ in place of $\fqs$ for the quasi-isodynamic plasmas. Table~\ref{tab:exponents} tabulates the details of the fits. The law explains most of the variance of the logarithm of the final error $\fqst$, as Extended Data Fig.~\ref{fig:dbqse} shows.
Moreover, Eq.~\eqref{eq:law} defines a ``crossover'' field error at which the coils add as much quasisymmetry error as the
plasma has,
\begin{equation}\label{eq:cross}
e_\times=\left(\frac{\fqs}{k_0}\right)^{1/p},
\end{equation}
which is a natural definition for the allowable coil field error before quasisymmetry substantially degrades. 
Below this value, the plasma primarily sets the quasisymmetry of the coil field, and above it the coils do. 

\begin{figure}[!htb]\centering
\widefig{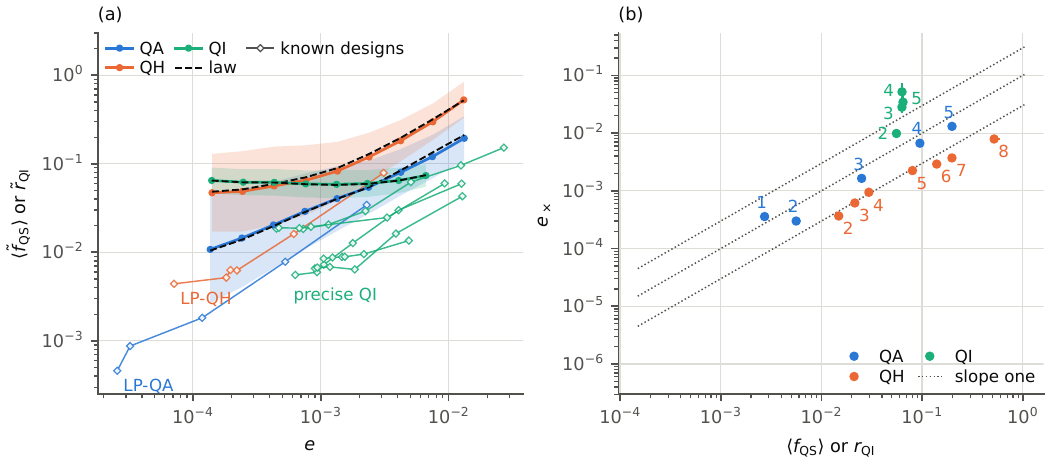}
\caption{\textbf{Field-error tolerance.} (a)~Final QS/QI error against the field error, geometric mean and one
standard deviation, with the fit of Eq.~\eqref{eq:law}. Diamonds mark the coil solutions of the precise
quasi-axisymmetric and quasi-helical plasmas of Landreman and Paul, LP-QA and LP-QH, and five precise quasi-isodynamic designs. 
(b)~Crossover field error of Eq.~\eqref{eq:cross} against the plasma's own quasisymmetry error or quasi-isodynamic
residual, one point per class and number of
field periods, labeled by $n_{\mathrm{fp}}$.}\label{fig:tol}
\end{figure}

Equations~\eqref{eq:law} and~\eqref{eq:cross} are remarkably simple scaling laws, agnostic to the plasma shape and
the coil shapes. The crossover is solely a property of the plasma quasisymmetry and a natural target for the field
error of coil optimization. It scales as
$\fqs^{1/p}$ with $p=0.98$, very close to linearly, as Fig.~\ref{fig:tol}b shows. A plasma
ten times \textit{more} quasisymmetric therefore tolerates about ten times \textit{less} field error.
The crossover is also surprisingly consistent. For the middle half of the quasisymmetric plasmas the crossover lies between about 0.04 and 0.6\%, so a good rule of thumb then is that coil optimization of a quasisymmetric plasma should target approximately a field error of 0.1\% in order to retain that level of quasisymmetry.

\begin{table}[!htb]\centering\small
\caption{\textbf{Fitted laws of the field error and of the tolerance.} Exponents of Eq.~\eqref{eq:elaw} and constants
of Eq.~\eqref{eq:law} for each class, with the share of the variance of the logarithm explained. The
tolerance law covers the three classes with the same $p$ but different $k_0$. Our coil solutions for the QI database use one curvature limit, so the
quasi-isodynamic fit has no exponent $d$.}\label{tab:exponents}
\begin{tabular}{lrrrrrrrr}\toprule
 & \multicolumn{5}{c}{field error, Eq.~\eqref{eq:elaw}} & \multicolumn{3}{c}{tolerance, Eq.~\eqref{eq:law}}\\
\cmidrule(lr){2-6}\cmidrule(l){7-9}
class & $a$ & $b$ & $c$ & $d$ & $R^2$ & $k_0$ & $p$ & $R^2$\\\midrule
quasi-axisymmetric & 2.94 & 1.15 & 0.28 & 1.60 & 0.54 & 12.9 & 0.98 & 0.82\\
quasi-helical & 2.75 & 2.74 & 1.60 & 1.38 & 0.48 & 34.0 & 0.98 & 0.81\\
quasi-isodynamic & 2.87 & 2.39 & $-0.68$ & -- & 0.68 & 4.41 & 0.98 & 0.95\\
\bottomrule
\end{tabular}
\end{table}

The law also warns against seeking more quasisymmetry than the coils can retain.
For instance, the precise quasi-axisymmetric plasma of Landreman and
Paul~\cite{landreman2022precise} has a quasisymmetry error of $9\times10^{-5}$
and a very small crossover of $5\times10^{-6}$. A new coil set with five coils per half period and a field error of about
$5\times 10^{-4}$ raises its quasisymmetry error eightyfold, as Fig.~\ref{fig:tol}a shows, in line with earlier coil designs for precise quasisymmetric plasmas~\cite{wechsung2022precise,wiedman2024qh,kaptanoglu_reactor-scale_2025,gil2026auglag}. 
Another rule of thumb is that
\textit{the field error should stay below a fifteenth of the quasisymmetry error of a quasi-axisymmetric plasma and a fortieth of that of a quasi-helical one}. 

The quasi-isodynamic plasmas of the database tolerate about ten times more field error, mainly because their residuals are modest, with a median $r_{\mathrm{QI}}$ of $6\times10^{-2}$. Nearly all their designs stay
below this crossover, so their curve in Fig.~\ref{fig:tol}a is flat and their crossovers are extrapolations of the
law. Five precise quasi-isodynamic designs~\cite{gil2026qss}, with $r_{\mathrm{QI}}$ of 5 to $20\times10^{-3}$, test the law directly, and do lie near the
quasisymmetric crossovers, as their lines in Fig.~\ref{fig:tol}a show.

\subsection*{Which harmonics of the field error matter}\label{sec:response}
\begin{figure}[!htb]\centering
\widefig{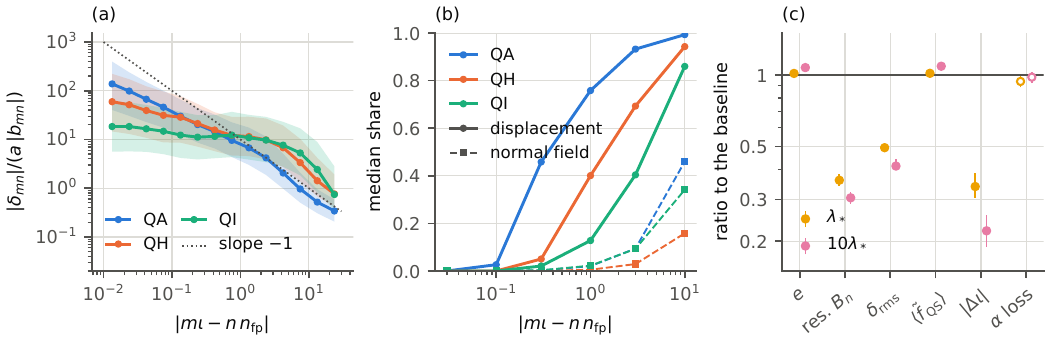}
\caption{\textbf{Resonant response of the plasma boundary.} (a)~Displacement of each harmonic of the outermost flux
surface over the normal field of the same harmonic, against the distance from resonance, median and quartiles over
the designs of the surface set. The dotted line has the slope
of Eq.~\eqref{eq:response}. (b)~Median share of the squared displacement, solid, and of the squared normal field,
dashed, carried by the harmonics closer to resonance than the distance on the horizontal axis. (c)~Ratios of the
field error, the weighted normal field, the boundary deviation, the quasisymmetry error and the error of the edge
rotational transform of the resonance-weighted designs to those of the baseline designs of the same plasmas, at the
weights $\lambda_*$ and $10\lambda_*$, weighted median and 95\% interval over 1{,}500 quasisymmetric
plasmas. Open markers give the ratio of the loss of alpha particles of the precise quasi-axisymmetric plasma.}\label{fig:resp}
\end{figure}

The coils also change the shape of the confined plasma, with the outermost flux surface of the coil field deviating from the target boundary nearly in proportion to the field error, driven largely by a few near-resonant harmonics. Near resonance a harmonic of the normal field keeps its sign along a field line over many turns, so the displacement it causes accumulates. The same resonance along field lines opens magnetic islands on rational surfaces, which degrade confinement. Each harmonic of the displacement $\delta$ of the outermost flux surface of the coil field thus follows the normal field of the coils at the same harmonic, amplified near resonance,
\begin{equation}\label{eq:response}
|\delta_{mn}|\approx\frac{R_0\,|b_{mn}|}{|m\iota-n\,n_{\mathrm{fp}}|},
\end{equation}
where $b_{mn}$ is a Fourier harmonic of the normal field over the field strength on the target, $\iota$ the rotational
transform at the edge and $R_0$ the major radius. On every design with well-defined final flux surfaces, the response falls nearly as
the inverse distance from resonance, as Fig.~\ref{fig:resp}a shows. The three harmonics nearest to resonance carry about half of the squared displacement of the quasi-axisymmetric designs, a quarter of that of the quasi-helical ones, and 5\% of that of the quasi-isodynamic ones, but these harmonics contribute less than 1\% of the squared normal field, as Fig.~\ref{fig:resp}b shows.

These few harmonics can be corrected at little cost, as demonstrated by re-optimizing 1{,}500 quasisymmetric plasmas with a resonance-weighted normal field in the objective. At the weight defined in Methods, the deviation of the outermost surface halves and the error of the edge
rotational transform falls by a factor of three, while the field error and the quasisymmetry error barely change, as
Fig.~\ref{fig:resp}c shows. Correcting the shape of the boundary does not improve confinement, however. The five-coil set of the precise quasi-axisymmetric plasma raises its loss of alpha
particles from 1.1\% for the target boundary to 7.6\%. For this plasma the same weight shrinks the deviation of
its boundary fivefold, more than the median halving over the 1{,}500 plasmas, and leaves this loss unchanged within the statistical error. Coil optimization should therefore weight the
harmonics near resonance when the shape of the boundary matters.

The added loss originates from magnetic ripple caused by the discrete coils, whereby the field strength rises near each coil and falls between them along a field line. This ripple drives the loss of trapped fast particles in both tokamaks~\cite{goldston1981confinement} and stellarators~\cite{paul2022energetic}. Removing the harmonics of the field strength with eight or more toroidal modes per field period returns the alpha loss to its value of the target boundary. Across the database, wherever the coils at least double the squared quasisymmetry error, these high-$n$ harmonics carry nearly all of the added error, and the ripple of the discrete coils alone carries
about half of it. The high-$n$ harmonics are thus a potential candidate target to optimize for better confinement.

A second benchmark tests this target on 85 quasisymmetric plasmas at a fixed number of coils. Each baseline design is optimized further with an added weight on the high-$n$ harmonics, as Methods details. The weight lowers the
high-$n$ symmetry breaking of the flux surfaces and raises the low-$n$ breaking by almost as much, so the alpha losses stay unchanged within the statistical error. At a fixed number of coils, the added symmetry error appears to move between harmonics without decreasing.
In other words, the high-$n$ harmonics dominate in most coil solutions because those
solutions have already reduced the low-$n$ error. The common rule that ripple dominates the alpha losses
therefore appears to hold only once the low-$n$ error is already small. 

\begin{figure}[!htb]\centering
\widefig{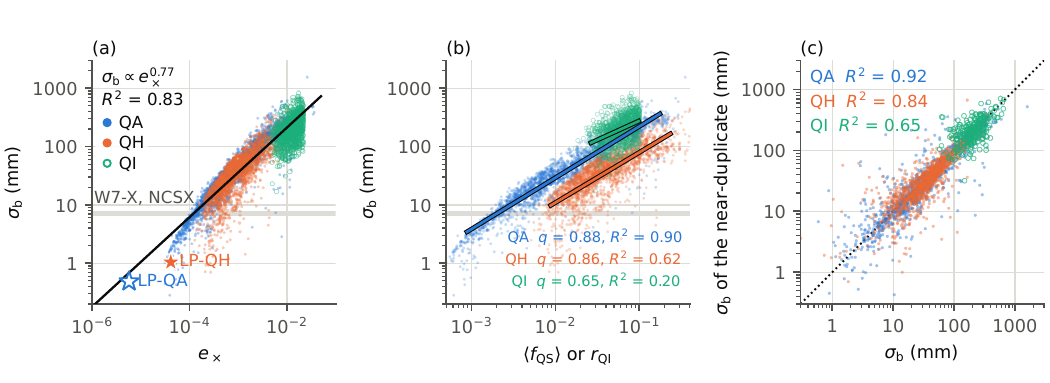}
\caption{\textbf{The plasma sets its tolerance to coil-build errors.} Filled markers have asymmetric
errors and open markers errors on every symmetry copy of a coil, which the quasi-isodynamic residual needs. (a)~Build
tolerance $\sigma_{\mathrm{b}}$ against the crossover field error $e_\times$ of Eq.~\eqref{eq:cross} for 6{,}182 devices. The line is
Eq.~\eqref{eq:build}. The grey band marks the coil-build-tolerance of W7-X and NCSX at ARIES-CS scale. Stars mark the
precise quasi-helical plasma of Landreman and Paul, LP-QH, and, with errors on every copy, their precise
quasi-axisymmetric plasma, LP-QA. (b)~The same devices against the plasma's error, $\fqs$ for the
quasisymmetric and $r_{\mathrm{QI}}$ for the quasi-isodynamic devices, with one power-law fit of exponent $q$
for each class. (c)~Build tolerance of a device against that of its near-duplicate for 2{,}657 pairs. $R^2$ is
the share of the variance of the logarithm that the pairs reproduce.}\label{fig:build}
\end{figure}

\subsection*{The plasma sets its tolerance to coil-build errors}\label{sec:build}
Tolerance to the errors of manufacture and assembly is usually built into the coils, through sensitivity analysis~\cite{zhu2018hessian,zhu2019hessian} and stochastic optimization~\cite{lobsien2018tolerances,lobsien2020improved,wechsung2022stochastic,glas2022global,gil2026stochastic,gallegos2026depth}. We find that the plasma mostly sets it. 
We perturbed 10{,}000 existing coil solutions, the
independently designed coil sets of 5{,}000 pairs of near-duplicate plasmas, with every coil randomly deformed by a
coil-build error at the reactor scale. We define the build tolerance $\sigma_{\mathrm{b}}$ of a device, a plasma with one of these coil sets, as the size of the coil-build error
at which the built coils add as much symmetry error as the plasma.

Two results show that this tolerance belongs to the plasma. First, it follows the plasma's crossover field error, as
Fig.~\ref{fig:build}a shows,
\begin{equation}\label{eq:build}
\sigma_{\mathrm{b}}\approx 7.3\,\mathrm{m}\;e_\times^{0.77}.
\end{equation}

Within each quasisymmetric class it also follows the plasma's error, with nearly the same exponent in both classes, shown in 
Fig.~\ref{fig:build}b, and the crossover absorbs the offset between them. Second, near-duplicate plasmas whose coils were designed independently tolerate nearly
the same coil-build error, as illustrated in Fig.~\ref{fig:build}c. A better coil design therefore gains little. Different coil
sets obtained for the same quasisymmetric plasma rarely tolerate a fifth more than the best design for that plasma. In contrast, tolerances differ between plasmas by a factor
of about 20 to 30.

From Eq.~\eqref{eq:build} the coil-build-tolerance of W7-X and NCSX, 6.4 and 8.0\,mm at the reactor scale, is placed at a
crossover of about 0.01\%. In contrast, precise QS designs like our solutions for LP-QA and LP-QH tolerate only about 0.5 and 1\,mm, while the median quasisymmetric and quasi-isodynamic devices of Fig.~\ref{fig:build}a tolerate about 36 and 200\,mm. 
How accurately the coils of a reactor must be built is therefore largely decided before they are
designed.

\subsection*{Implications for stellarator design}\label{sec:discussion}

Across 193{,}348 vacuum stellarators, the plasma decides most of what makes coils hard to design and to build.
The database confirms across a large population, theoretical arguments~\cite{sengupta2026optical,rodriguez2026coilfeatures} and
earlier measures of coil difficulty~\cite{landreman2016efficient,kappel2024gradient,hudson2018differentiating}, and it
quantifies how well the gradient scale length serves as a proxy for the coils in plasma
optimization~\cite{cadena2025constellaration,cadena2026chord}.

The precision required of the coils also follows from the plasma, as its crossover is known before any coil is
designed and spans orders of magnitude between plasmas. Plasma optimization could therefore target coil difficulty and build tolerance
directly by asking for a crossover above the field error that the planned coils can reach and a build tolerance above the accuracy
of past machines. The neural network
trained here could serve as such a target at negligible cost. Less directly, one could simply optimize for the minimal amount of quasisymmetry that retains low fast-ion losses; work in stellarator design using direct fast-ion confinement optimization~\cite{bindel2023direct,landreman2027bayesian}, rather than targeting QS or QI, may therefore benefit significantly from more buildable coils. 

These findings have limits nonetheless, they are observational and report associations, and each plasma and coil count is
solved from a single initial condition. The fields are vacuum
fields on a fixed boundary, so the effect of plasma pressure remains open. Other reactor-relevant constraints and
stellarators of other types such as piecewise omnigenous fields~\cite{velasco2024piecewise} or designs optimized by
tracing fast ions~\cite{bindel2023direct}, may behave differently. The same trade between precision and tolerance should also hold for stellarator fields produced by other discrete sources,
such as permanent magnets, arrays of dipole coils, or helical coils, since the various scaling laws are relatively indifferent to the coils.

\bibliographystyle{naturemag}
\bibliography{refs}

\clearpage
\section*{Methods}\label{sec:methods}

\subsection*{Plasmas and filters}\label{sec:mfilter}
Of the 371{,}701 plasmas of QUASR~\cite{quasr_zenodo}, we apply five
filters to remove poor stellarator designs, such as those of very high elongation, and then retain 161{,}192, 78{,}312 quasi-axisymmetric and 82{,}880 quasi-helical. Of the 72{,}536 plasmas of ConStellaration~\cite{cadena2025constellaration}, we apply four filters and retain 32{,}156 plasmas with one to five field periods. Every plasma is then scaled to
ARIES-CS~\cite{najmabadi2008aries}, with a minor radius of 1.70\,m and a mean field strength of 5.7\,T on the axis.
The companion paper~\cite{gil2026fastcoil} gives the filters and their thresholds.

\subsection*{Coil designs and scans}\label{sec:mscans}
Every design solves the same constrained problem, and the scans differ only in its limits,
\begin{equation}\label{eq:pgn}
\min_x\ F(x)\quad\text{subject to}\quad g(x)\le0,
\end{equation}
where $x$ holds the Fourier coefficients of the $N_c$ base coils of one half field period, of order up to 12, and
their current ratios. The physical coils are the images of the base coils under the field-period rotations and
stellarator symmetry~\citeNPM{dewar1998symmetry}. The objective $F$ is the normalized squared normal field of the coils on
one half period of the boundary~\cite{zhu2018focus,wechsung2022precise}. The constraints $g$ bound the length of each
coil, the curvature, the mean squared curvature and the coil--coil and coil--surface distances. Scan~4 adds limits on
the curvature-weighted torsion~\citeNPM{huslage2025strain}, the nonconvexity and the largest force per unit
length~\citeNPM{hurwitz2024regularized,hurwitz2025forces}. The solver, described in the companion paper~\cite{gil2026fastcoil}, imposes the limits through an augmented
Lagrangian algorithm with Gauss--Newton subproblems and rejects every step that links two coils. 

Extended Data Table~\ref{tab:limits} gives the limits and sizes of the five scans. 
Each plasma is solved at three consecutive numbers of coils per half period in scans~1, 2, 4 and~5 and at four or five
in scan~3, all between two and eight. The companion paper~\cite{gil2026fastcoil} gives the rule that sets these numbers
from the size of the plasma. Each pair of a plasma and a coil count is solved once, from an offset of the boundary with a
small random perturbation or, in scan~3, from circles, in order to generate additional variation in the final coils. 

\subsection*{Samples}\label{sec:msamples}
Every analysis that we present relies on the overall dataset and two subsets, where the overall dataset holds all designs, 1{,}949{,}661 for the QUASR scans and
94{,}811 for the ConStellaration scan. The field-error law of
Eq.~\eqref{eq:elaw} uses all designs. The neural network uses all designs of four fifths of the plasmas and keeps the
last fifth as its test set. 

The first subset contains quasisymmetric designs where the QS error is defined on all nine QFM surfaces, which fails
where the coil field has islands or chaos near the surface or the surface intersects itself. This ``surface set'' contains
85\% of the quasisymmetric designs from the full database, and 
designs that are left out are mostly low-quality coil solutions, with a median field error of $4\times10^{-2}$ against $4\times10^{-3}$ for the
surface set. A quasi-isodynamic design is included in the surface set when its Boozer coordinates
are one to one on the outermost surface, which the quasi-isodynamic residual needs and which holds for 62\% of the designs. The final symmetry error exists only on the surface set, which the tolerance panels of Extended Data
Fig.~\ref{fig:dbqse} therefore show.

The second subset holds the best design of each plasma
in the surface set, its feasible design of smallest field error or, where none is feasible, its design with unlinked
coils of smallest field error. The tolerance law, the crossovers, the
displacement spectrum and the resonant response use both of the two subsets where appropriate.  
The two benchmarks, the harmonic analysis of the added quasisymmetry error and the known designs draw their own
samples as appropriate from one of the datasets.

\subsection*{Flux surfaces and quasisymmetry}\label{sec:msurf}
On surface $j$ the two-term quasisymmetry error of a field with helicity $(M,N)$ is
\begin{equation}\label{eq:fqs}
f_{\mathrm{QS},j}=\frac{(N-\iota_j M)\,(\bm B\times\nabla B)\cdot\nabla\psi-MG_j\,\bm B\cdot\nabla B}{\bar B_j^{3}},
\qquad
\fqs=\Bigl(\sum_{j=1}^{9}W_j\,\bigl\langle f_{\mathrm{QS},j}^{2}\bigr\rangle_j\Bigr)^{1/2},
\end{equation}
where $\psi$ is the toroidal flux over $2\pi$, $\iota_j$ and $G_j$ the rotational transform and poloidal current
function of the surface, $W_j$ are the appropriate volume weights, $\langle\cdot\rangle_j$ the flux-surface average on a surface, and $\bar B_j=\langle|\bm B|\rangle_j$.
We consider vacuum
fields with no toroidal current, so the term in $I$ of Landreman and Paul~\cite{landreman2022precise} vanishes. Landreman and Paul divide by $B^3$ point by point and do not take the square root. The quasi-isodynamic error term compares the field strength along field lines in Boozer coordinates with a precisely quasi-isodynamic field built from it and sums the squared differences. We evaluate it with the implementation and settings of
ConStellaration~\cite{cadena2025constellaration}, and $r_{\mathrm{QI}}$ is its square root.

Every design is post-processed with
nine quadratic-flux-minimizing surfaces~\cite{dewar1994qfm} of its coil field, which approximate flux surfaces where
the field has them. 

On each surface we compute the rotational transform and the two-term quasisymmetry
error. We also compute Boozer coordinates~\citeNPM{boozer1981} and the Boozer residual, the share of
the spectrum of the field strength for $m,|n|\le16$ that breaks quasisymmetry, as in
QUASR~\cite{giuliani2024comprehensive}. The deviation of the outermost surface is its root-mean-square distance from the target
boundary over the minor radius. The surfaces of every design were computed in single precision on 128 poloidal by 64 toroidal points per half
field period, a grid on which they are converged. 

\subsection*{Fits of the crossover law}\label{sec:mlaw}
Equation~\eqref{eq:law} is fitted by least squares in the logarithm of the final error on all designs of the surface
set, with one $p$ shared by the three classes and one $k_0$
per class. The crossovers of Fig.~\ref{fig:tol}b come from separate fits of one $k_0$ and one $p$ to each class and
number of field periods on the same designs. There are twelve quasisymmetric groups, quasi-axisymmetric with one to
five field periods and quasi-helical with two to eight, and four quasi-isodynamic groups with two to five field
periods. The crossover of a group is evaluated at the median error of its plasmas. Its 95\% interval comes from
repeating the fit on random resamples of the plasmas, drawn with replacement~\citeNPM{efron1979bootstrap}. The
crossovers of the quasi-isodynamic plasmas lie above the 99th percentile of the field errors of their designs, so they
are extrapolations.

For a QUASR plasma, $\fqs$ is that of the field of the coils that QUASR designed together with its boundary, the
reference coils. These coils leave a small field error on the boundary~\cite{gil2026fastcoil}, and we validated that
the tolerance law does not depend on it.

\subsection*{Displacement spectrum and resonant response}\label{sec:mresp}
The displacement $\delta$ of the outermost surface from the target boundary and the normal
field $\bm B\cdot\bm n/|\bm B|$ of the coils on the target are expanded in the angles of the target over all of the
harmonics with $m,|n|\le12$, with coefficients $\delta_{mn}$ and $b_{mn}$. The distance of a harmonic from resonance is
$|m\iota-n\,n_{\mathrm{fp}}|$, with $\iota$ the edge rotational transform of the coil field. Fitted within each
design, the logarithm of $|\delta_{mn}|$ has exponents of $-0.93$ to $-1.09$ in the distance from resonance and 0.30 to
0.70 in $|b_{mn}|$, where Eq.~\eqref{eq:response} gives $-1$ and 1. 

The benchmark of Fig.~\ref{fig:resp}c adds to the objective of stage two the penalty
$\tfrac{\lambda}{2}\sum_{m,n}b_{mn}^2/[(m\iota-n\,n_{\mathrm{fp}})^2+\epsilon^2]$, with
$\epsilon=0.1$. The resonance-weighted normal field is
the square root of this sum. The benchmark solves each plasma under the limits of scan~2 from the same start with $\lambda=0$ as the baseline,
with $\lambda_*$ and with $10\lambda_*$, where $\lambda_*=32$ makes the penalty equal to the squared normal field of
the median baseline design. The sample holds 125 plasmas in each of the twelve quasisymmetric groups of the crossover
fits. Their medians are weighted to restore the proportions of
the groups, and their 95\% intervals come from resamples of the plasmas within groups.

The high-$n$ benchmark instead weights the harmonics with $|n|\ge\min(8,2N_c)$, which include the ripple of the
coils, over $m\le12$ and $|n|\le24$. Its weight $\lambda_h=2.53$ is the inverse of the median share of these harmonics
in the squared normal field of the baseline designs. Starting from the baseline designs of eight plasmas of each
group, 85 in all once the coil count is limited to six, it solves at $0.1\lambda_h$, $0.3\lambda_h$, $\lambda_h$ and
$3\lambda_h$.

\subsection*{Known designs and alpha particles}\label{sec:mknown}
Known designs from the literature and existing devices allow us to test the scaling laws outside the database sample. They are the precise quasi-axisymmetric and quasi-helical plasmas of Landreman and
Paul~\cite{landreman2022precise}, called LP-QA and LP-QH, and seven plasmas from recent quasi-single-stage
work~\cite{gil2026qss}, five precise quasi-isodynamic designs, one less precise quasi-isodynamic design and a W7-X
plasma.
Their boundaries are solved, at three to eight coils per half period under the
limits of scans~1 and~2. 
The
measured crossover of a design is the $e_\times$ of Eq.~\eqref{eq:law}, with the $p$ of its class, fitted to its
measured errors. Figure~\ref{fig:tol}a shows the coil solutions of LP-QA, LP-QH and the five precise quasi-isodynamic designs. 

A fixed-boundary equilibrium on the outermost surface is computed with VMEX~\citeNPM{vmex}, a reimplementation
of VMEC~\citeNPM{hirshman1983vmec}, at poloidal and toroidal orders of 14, which resolve the ripple of five coils per
half period. At the size of ARIES-CS, two sets of 4{,}000 alpha particles of 3.5\,MeV, born with the fusion rate, are
followed as guiding centres in Boozer coordinates for 0.2\,s with FIRM3D~\citeNPM{firm3d} and lost when they cross the
outermost surface. The ripple checks zero the Boozer harmonics of the field strength with $|n|\ge8$ field periods, or
the symmetry-breaking ones with $0<|n|<8$, and follow the same particles.

\subsection*{Coil-build errors}\label{sec:mbuild}
A coil-build error displaces each coil by a smooth random deformation, the error model of stochastic stage-two
optimization~\cite{wechsung2022stochastic,gallegos2026depth}. Each Cartesian component of the displacement along a
coil is a periodic Gaussian process with a squared-exponential covariance, a correlation length of half the coil
length and a standard deviation $\sigma$ at the reactor scale. 

The coil-build-tolerance of W7-X, approximately 2\,mm on a minor radius of
0.53\,m~\cite{bosch2013w7x,pedersen2016w7x}, and of NCSX, 1.5\,mm on 0.32\,m~\cite{neilson2010ncsx}, scale to about 6.4 and
8.0\,mm at the ARIES-CS minor radius of 1.70\,m.

The study perturbs coil sets that already exist in the database with a sample of 5{,}000 disjoint pairs of near-duplicate
plasmas, 1{,}700 quasi-axisymmetric, 1{,}700 quasi-helical and 1{,}600 quasi-isodynamic, drawn evenly over ten groups
of the plasma's error. Each plasma of a pair has its own coil set, designed independently of that of the other plasma, and every coil set is perturbed sixteen times. We draw eight random deformations of its coils and apply each of them at two
sizes, $\sigma_0/2$ and $2\sigma_0$, where $\sigma_0$ is a first estimate of the tolerance of the design. This estimate
is Eq.~\eqref{eq:sigmab} below with $Q$ predicted from the field error that the displaced coils add to first order,
converted to symmetry error by a factor fitted on earlier perturbations of quasisymmetric stellarators. For the
quasisymmetric stellarators $\sigma_0$ has a median of about 5\,cm and is capped at 30\,cm, and for nearly
all quasi-isodynamic stellarators it is 10\,cm. The nine surfaces of the database and the symmetry error on them are
computed for each perturbed coil set, called a built coil set below.

We can derive the build tolerance of a stellarator from the symmetry errors by first noticing that for one draw the squared error of the
built coils differs from that of the unperturbed coils, $\fqst_0^2$, by a term linear in $\sigma$ and a term quadratic
in $\sigma$. The two sizes of the draw are combined so that the linear term cancels, which leaves the quadratic
coefficient of that draw. Then, these coefficients are averaged over the valid draws of the device (at least four)
which gives the coefficient $Q^2$ of the mean squared error,
\begin{equation}\label{eq:qgrowth}
\bigl\langle\fqst^2\bigr\rangle_{\mathrm{draws}}=\fqst_0^2+Q^2\Bigl(\frac{\sigma}{\sigma_{\mathrm{ref}}}\Bigr)^{2},
\end{equation}
with $\sigma_{\mathrm{ref}}=1$\,cm, so that $Q$ is the symmetry error added by a coil-build error of 1\,cm. Finally, the
built coils add as much symmetry error as the
plasma has when their mean squared error reaches $2\fqs^2$, which gives the build tolerance
\begin{equation}\label{eq:sigmab}
\sigma_{\mathrm{b}}=\sigma_{\mathrm{ref}}\,\frac{\bigl(2\fqs^2-\fqst_0^2\bigr)^{1/2}}{Q},
\end{equation}
and the same form with $r_{\mathrm{QI}}$ for the quasi-isodynamic plasmas. 

A device is left out when its $Q^2$ lies below twice its standard error over the draws. Such devices have large
tolerances and outliers dominate the fit. Figure~\ref{fig:build}a and b show the 6{,}182 devices that remain and
Fig.~\ref{fig:build}c the 2{,}657 pairs in which both devices remain. Equation~\eqref{eq:build} is a least-squares
fit of $\log\sigma_{\mathrm{b}}$ on $\log e_\times$ over these devices, with $R^2=0.83$. The fit is made in logarithms because the
tolerances span three decades, and a fit of the tolerances themselves would be set by the few largest ones. The share that near-duplicates reproduce is one minus the
ratio of the variance of the difference of the logarithms within a pair to twice the variance of the logarithm over
the class. LP-QA and LP-QH tolerate only about 0.5 and 1\,mm. 

\subsection*{Coil-difficulty statistics}\label{sec:mstudies}
We performed three studies in order to relate the difficulty and the shape of the coils to the plasma, looking at scaling laws of the symmetry error, coil metric predictions from the boundary using a neural network, and direct correlations between coil and plasma metrics. The power law of the field error is a least-squares fit of its logarithm in each class,
given in Table~\ref{tab:exponents} and drawn in Extended Data Fig.~\ref{fig:dbqse}.

The neural network takes as input all of the Fourier
coefficients of the boundary up to order 12, normalized by the minor radius, the number of field periods, the helicity, the Fourier order of the boundary, the aspect
ratio, the number of coils, the label of the scan (which prescribes the coil limits desired for the output), and the offset of the number of coils from the default number. It predicts the logarithms of the final
coil metrics of Extended Data Fig.~\ref{fig:dbboundary}b with three hidden layers of 256 units. The network is also trained on the coil sets of QUASR to maximize the amount of training data, and every score is measured on plasmas that the network has not seen. Then, the
plasmas are split into five parts, and each part is predicted by a network trained on the other four. A separate test
set of one fifth of the plasmas agrees with these scores. Note that these scores leave out diverged designs, 0.19\% of the
quasi-axisymmetric, 2.6\% of the quasi-helical and 0.17\% of the quasi-isodynamic designs, where a design counts as
diverged when its largest curvature exceeds twice the limit of its scan, its force exceeds $10^{6}$\,MN or its coils
are linked. Near-duplicate plasmas differ in their smallest field error by a scatter of about 5\% of the variance
of its logarithm, which sets the ceiling of about 95\%. The quasi-isodynamic
coils almost all reach the length and curvature limits, so these two metrics carry no variance and are omitted.

The correlations among the coil and plasma metrics are shown in Extended Data Fig.~\ref{fig:bcoil}, where the coil-shape results are Spearman rank correlations within groups of one class, one number of field periods and one
number of coils per half period, which hold fixed the choices that affect boundary measures and coil metrics together.
Each symmetry class uses a single parameter scan so that all designs share consistent constraints, specifically, the feasible designs from scan~2 for quasisymmetric plasmas and scan~5 for quasi-isodynamic plasmas, taking one coil set per plasma and coil count. We restrict our analysis to groups containing at least 60 designs (yielding 24 quasi-axisymmetric, 27 quasi-helical, and 15 quasi-isodynamic groups). Within each group, every metric is converted to its rank, these ranks are then pooled across all groups within a given class to compute Spearman rank correlations. The fraction of rank variance explained by a single metric is given by its squared correlation, while the variance explained by multiple metrics is measured by the $R^2$ of a linear least-squares fit to their ranks.

We next evaluated four geometric measures of the plasma boundary: the aspect ratio $A$, the minimum magnetic-field gradient scale length $L_{\nabla B}$ on the boundary, and two field-line-following quantities normalized by the minor radius $a$~\cite{pavone2026geodesic},
\begin{equation}
\mathcal T = a\langle|\tau_g(\mathbf t)|\rangle,\qquad \mathcal K = a\langle|\kappa_n(\mathbf t)|\rangle,
\label{eq:fieldline}
\end{equation}
where $\tau_g$ and $\kappa_n$ denote the geodesic torsion and normal curvature along the unit tangent vector $\mathbf t$ of the reference coil field. Using forward stepwise selection, we added these measures one at a time, selecting at each step the variable that yielded the largest increase in explained within-group rank variance. For quasisymmetric plasmas, $L_{\nabla B}$ was selected first for every coil metric except non-planarity, where $\mathcal T$ entered first. Across every symmetry class and coil metric, combining just $L_{\nabla B}$, $\mathcal T$, and $\mathcal K$ accounts for within $0.1$ of the total within-group rank variance explained by the full set of candidate boundary features, which also included the geodesic torsion and normal curvature of the boundary coordinate curves, the principal, mean, and Gaussian surface curvatures~\cite{sengupta2026optical,rodriguez2026coilfeatures}, and the 95th percentiles of field-line curvature and torsion.

Explained variance is computed on within-group ranks for the coil shapes, on log-transformed variables for the scaling laws and network-predicted field errors and forces, and on raw metrics for network-predicted coil geometry. All train–test splits keep designs from the same plasma together, confidence intervals are derived from bootstrap resampling of whole plasmas with replacement~\citeNPM{efron1979bootstrap}, and multiple comparisons within each test family are controlled at a $5\%$ false discovery rate~\citeNPM{benjamini1995fdr}. Given our large sample sizes, nearly all associations are statistically significant, so we focus on their sign and effect size.

\subsection*{Use of large language models}\label{sec:mllm}
Anthropic large
language models were used to implement and run the code and to help prepare the manuscript, including the figures and
revisions of the text. The authors directed all of their use, reviewed and revised all text and take full
responsibility for the content of this paper.

\section*{Data availability}\label{sec:data}
The coil database, its data dictionary, the flux surfaces, vacuum properties of every design
are available at \url{https://doi.org/10.5281/zenodo.25127497}.

\section*{Code availability}\label{sec:code}
The coil optimization code XCoil is available at \url{https://github.com/PedroFranciscoGil/XCoil} under the MIT
license. The scripts of the studies are available from the corresponding author upon request.

\bibliographystyleNPM{naturemag}
\bibliographyNPM{refs}

\section*{Acknowledgements}\label{sec:ack}
The authors acknowledge support from a Google Award for Machine Learning Research and Education with TPUs and a Google.org Impact Challenge AI for Science award, for
the project ``Transport-consistent optimization of high-beta stellarators''. This work was facilitated through the use of the Tillicum GPU
cluster at the University of Washington, operated by UW-IT Research Computing. This work used the DeltaAI system at
the National Center for Supercomputing Applications, award OAC 2320345, through allocation PHY260492 from the Advanced
Cyberinfrastructure Coordination Ecosystem: Services \& Support program, ACCESS, which is supported by National Science
Foundation grants \#2138259, \#2138286, \#2138307, \#2137603 and \#2138296.

\section*{Author contributions}\label{sec:contrib}
P.~F.~Gil contributed the conceptualization, the methodology, the software and the review and editing of the
manuscript. A.~A.~Kaptanoglu contributed the conceptualization, the software, the investigation, the data curation and
the original draft.

\section*{Competing interests}\label{sec:competing}
A.~A.~Kaptanoglu reports outside consulting activity with Stellarex Energy, which has no overlap with this work.
P.~F.~Gil declares no competing interests.

\section*{Additional information}\label{sec:addinfo}
Correspondence and requests for materials should be addressed to Pedro F.~Gil.

\clearpage
\section*{Extended Data}\label{sec:extended}
\setcounter{figure}{0}
\setcounter{table}{0}
\renewcommand{\figurename}{Extended Data Fig.}
\renewcommand{\tablename}{Extended Data Table}
\renewcommand{\theHfigure}{ed.\arabic{figure}}
\renewcommand{\theHtable}{ed.\arabic{table}}

\begin{edfigure}\centering
\includegraphics[scale=0.8]{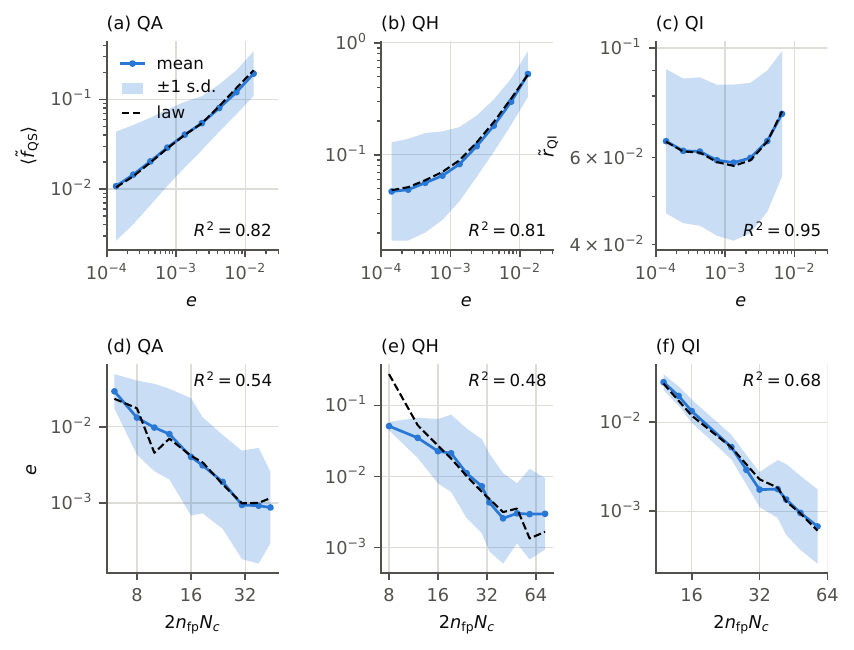}
\caption{\textbf{Scaling laws of the quasisymmetry error and of the field error.} Designs of scans~1 to~4 for the
(a,~d)~quasi-axisymmetric and (b,~e)~quasi-helical plasmas and of scan~5 for the (c,~f)~quasi-isodynamic ones, on
the surface set in (a)~to~(c), since the final error exists only there, and on all designs in (d)~to~(f), as in
Table~\ref{tab:exponents}. (a)~to~(c)~Two-term QS error of the coil field, and the QI residual on the outermost
surface against the field error, with the fit of Eq.~\eqref{eq:law} dashed. (d)~to~(f)~Field error against the total number of coils, with Eq.~\eqref{eq:elaw} dashed. 
Lines and bands are the geometric mean and one standard deviation of the logarithm,
and $R^2$ is that of the logarithms.}\label{fig:dbqse}
\end{edfigure}

\begin{edfigure}\centering
\includegraphics[scale=1]{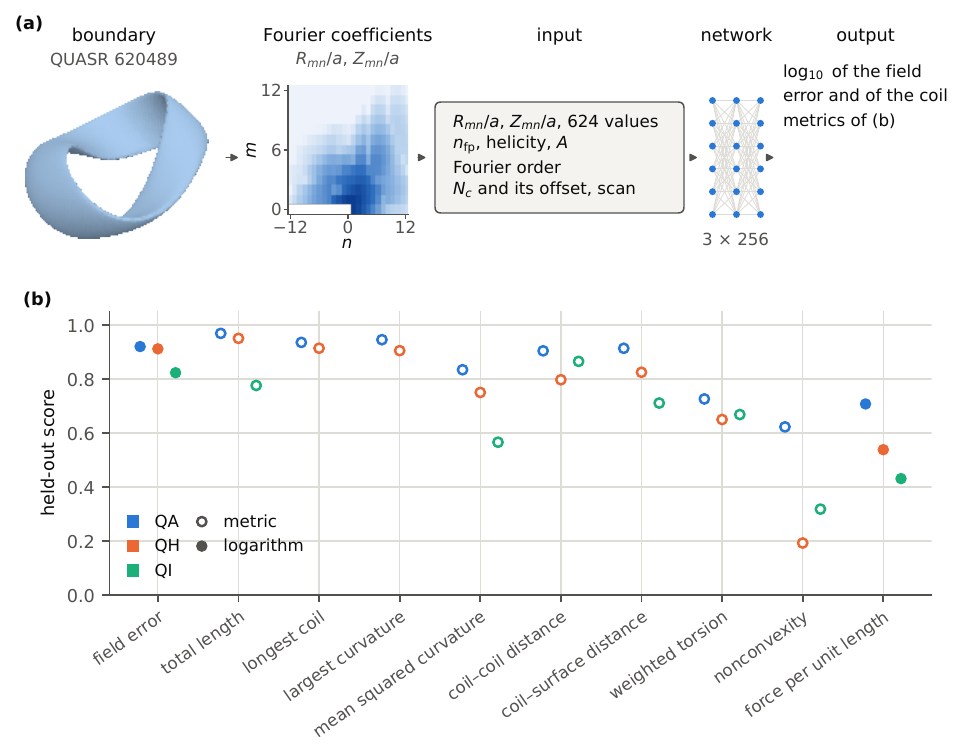}
\caption{\textbf{Coil metrics predicted from the plasma boundary.} (a)~Input and output of the network. $R_{mn}$ and $Z_{mn}$ are the Fourier coefficients of the boundary and $a$ is its
minor radius.
(b)~$R^2$ on plasmas held out of the training, for each class (open markers), and of the logarithm of the field error and the force (filled markers). The longest
coil and the largest curvature of the quasi-isodynamic designs are essentially always at the upper bound and therefore are not shown.}\label{fig:dbboundary}
\end{edfigure}

\begin{edfigure}\centering
\includegraphics[scale=0.8]{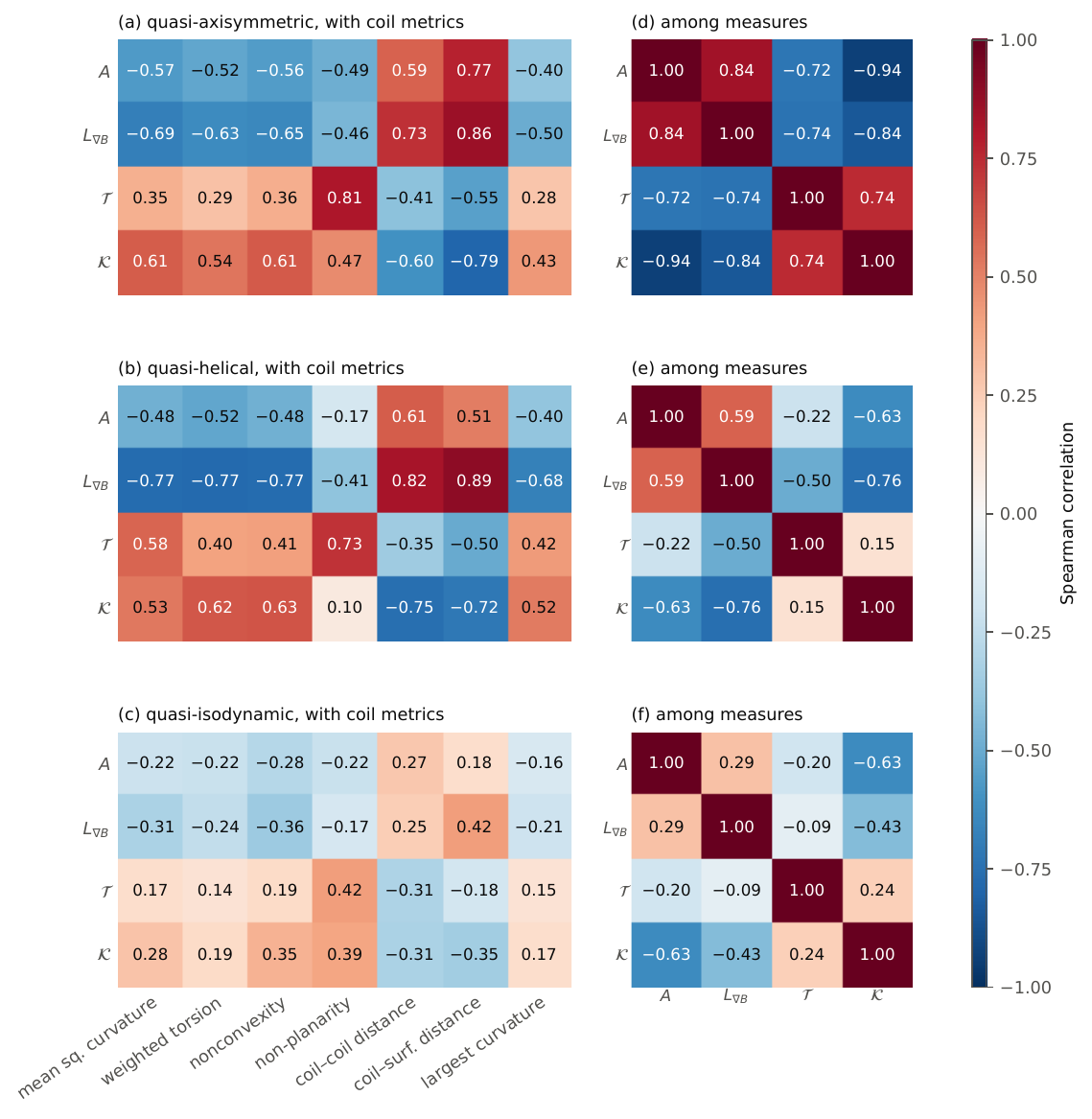}
\caption{\textbf{Shape of the boundary against shape of the coils.} (a)~to~(c)~Spearman correlation of each
geometric measure with each coil metric within groups of equal class, field periods and coil count, on the feasible
designs of scan~2 for the quasi-axisymmetric and quasi-helical plasmas and of scan~5 for the quasi-isodynamic ones, in
24, 27 and 15 groups. (d)~to~(f)~The same correlations among the measures of the plasma shape.}\label{fig:bcoil}
\end{edfigure}

\begin{edtable}\centering\small
\caption{\textbf{Limits and sizes of the five scans.} Every scan retains a coil--coil distance of 0.7\,m, a
coil--surface distance of 1.3\,m and a mean squared curvature of 0.5\,m$^{-2}$. Scan~4 upper bounds the curvature-weighted
torsion to 0.5\,m$^{-1}$, the nonconvexity to 0.02\,m$^{-2}$ and the force per unit length to 80\,MN/m. Scan~5 solves six to eight coils per half period for one to three field periods, five to seven
for four and four to six for five.
}\label{tab:limits}
\begin{tabular}{lccccc}\toprule
scan & 1 & 2 & 3 & 4 & 5\\\midrule
plasmas & QUASR & QUASR & QUASR & QUASR & ConStellaration\\
length per coil (m) & 50 & 40 & 40 & 50 & 40\\
curvature (m$^{-1}$) & 1.0 & 0.5 & 0.25 & 0.5 & 0.5\\
torsion, nonconvexity, force & -- & -- & -- & bounded & --\\
coils per half period & 2 to 8 & 2 to 8 & 2 to 8 & 2 to 8 & 4 to 8\\
coil counts per plasma & 3 & 3 & 4 or 5 & 3 & 3\\
initialization & offset & offset & circle & offset & offset\\
optimizations & 445{,}491 & 444{,}761 & 614{,}648 & 444{,}761 & 94{,}811\\
feasible designs & 253{,}741 & 327{,}693 & 396{,}117 & 178{,}424 & 45{,}886\\
feasible with $e<10^{-3}$ & 121{,}986 & 59{,}198 & 26{,}927 & 58{,}657 & 12{,}771\\\bottomrule
\end{tabular}
\end{edtable}

\end{document}